\documentclass[a4paper]{article}

\usepackage{authblk}
\usepackage[utf8]{inputenc}
\usepackage[T1]{fontenc}
\usepackage{pslatex}
\usepackage[english]{babel}
\usepackage{amsmath,amssymb,amsfonts}
\usepackage{amsthm}
\usepackage{graphicx}
\usepackage{booktabs}
\usepackage{paralist}
\usepackage{url}
\usepackage{microtype}
\usepackage{cite}
\usepackage{xcolor}
\usepackage{multirow}
\usepackage{algorithm}
\usepackage[noend]{algpseudocode}
\usepackage{listings}
\usepackage{hyperref}

\usepackage{xspace}

\newcommand{\toolname}{Guard}
\def\tool{\textsc{\toolname}\xspace}

\newcommand{\glitchname}{Glitch}
\def\glitch{\textsc{\glitchname}\xspace}

\definecolor{mynumbercolor}{RGB}{0,153,51}

\lstdefinestyle{yaml}{
	language=,
	morekeywords={name, hosts, tasks, mysql_db, user, user_credential, login_host, state, uri, url, method, return_content, register },
	sensitive=false,
	comment=[l]{\#},
	showstringspaces=false,
	basicstyle=\ttfamily\small,
	keywordstyle=\color{blue},
	commentstyle=\color{mynumbercolor},
	stringstyle=\color{red},
	numbers=left,
	numberstyle=\tiny\color{gray},
	stepnumber=1,
	numbersep=5pt,
	backgroundcolor=\color{white},
	tabsize=2,
	frame=single,
	breaklines=true,
	captionpos=b,
	escapeinside={\%*}{*)},
	moredelim=**[is][\color{red}]{@}{@},
}

\providecommand{\keywords}[1]{\noindent\textbf{\textit{Keywords }} #1}

\begin{document}
	
	\title{\tool: Robust Detection of Hardcoded Secrets in Ansible Playbooks}
	
	\author[1]{Matteo Grella}
	\author[1]{Willem Jonker}
	\author[1]{Andrea Continella}
	\author[1]{Luca Mariot}
	
	\affil[1]{{\normalsize Semantics, Cybersecurity \& Services Group, University of Twente, Enschede, The Netherlands}\protect\\
		{\small \texttt{\{m.grella, w.jonker, a.continella, l.mariot\}@utwente.nl}}}
	
	\maketitle
	
	\begin{abstract}
		\noindent
		The adoption of DevOps practices and Infrastructure as Code (IaC) has transformed IT and cloud infrastructure management, but it also introduces new security challenges, as entire infrastructures are now defined in code. Existing detection tools for security smells are rule-based, matching configuration keys against keyword lists that must be curated and maintained by hand, or are learned models that operate on module-level metadata rather than on the configuration as written. In this paper we present GUARD, a learned classifier for hardcoded secrets that relies only on the key names found in IaC playbook files. Unlike regex-based approaches, GUARD does not depend on a fixed vocabulary, as it identifies variants of known secret key names and continues to flag keys whose tokens never appear in its training set. We compare GUARD against GLITCH, the state-of-the-art regex-based detector for Ansible, and three zero-shot large language models, namely Sonnet 4.6, Fable 5, and Mistral 7B. On F1 and precision, Sonnet 4.6 and Fable 5 significantly outperform GUARD, while GUARD in turn significantly outperforms GLITCH and Mistral 7B; on recall, however, GUARD is statistically indistinguishable from Sonnet 4.6 and Fable 5. Unlike commercial LLMs, GUARD attains this recall parity at a negligible inference cost with fully deterministic predictions, and without transmitting potentially sensitive IaC data to a third-party service. We further conduct an ablation study that incrementally strips the vocabulary GLITCH relies on: GLITCH's detection collapses once the list is exhausted (F1 from 0.662 to 0.000), whereas GUARD, retrained on the remaining key names, retains an F1 of 0.287 at a precision that never leaves [0.783, 0.868]. Losing keyword coverage therefore induces a trade-off for GUARD on recall, but not on reliability.
	\end{abstract}
	
	
	\section{Introduction}
	The increasing adoption of DevOps practices and the development of Infrastructure as Code (IaC, declarative languages for defining the deployment of resources) have transformed how organizations manage their IT and cloud infrastructures~\cite{morris2016infrastructure,ArtacBNGT17,Guerriero2019,SouzaFS23}. Instead of manually configuring servers and services, developers and system administrators nowadays define the topology and configuration of entire infrastructures by means of \emph{code}, enabling faster provisioning and ease of replication.
	
	Despite its advantages, the adoption of IaC also introduces new security challenges. Since entire infrastructures are now defined in code and IaC is widely used in cloud environments that are directly exposed to the Internet, misconfigurations (also known as \emph{security smells}~\cite{Rahman2019}) have widespread impacts~\cite{RahmanW21}. In fact, analogously to code smells that indicate possible maintenance issues~\cite{TufanoPBOPLP17}, security smells are patterns indicating a security weakness.
	
	Prior research has laid the foundation for detecting misconfigurations in IaC scripts through regex-based tools such as SLIC~\cite{Rahman2019}, SLAC~\cite{rahman2021slac}, and \glitch~\cite{saavedra2023polyglot}, which detect several classes of security smells. These tools are effective on smells that exhibit stable, syntactically recognisable
	patterns, e.g., weak cryptographic algorithms, invalid IP address binding, and the use of HTTP without TLS. Their accuracy drops, however, on smells such as hard-coded secrets, whose detection depends on identifier names that developers are free to choose. For example, a regular expression built on a fixed keyword list (e.g., \texttt{password}, \texttt{secret},
	\texttt{key}) inevitably misses the countless variants adopted in deployment practice.
	
	More generally, regex-based detectors are not easily adaptable to an environment of evolving security requirements and best practices, since the regular expressions they use are fixed. Consequently, supporting new smells, or even variants of existing ones, demands substantial manual effort. In other words, state-of-the-art detection methods such as \glitch lack the \emph{flexibility} needed to keep pace with the continuous evolution of the cybersecurity landscape.
	
	This paper introduces \tool, a novel detection approach for hardcoded secrets that leverages machine learning to overcome the limitations of regex-based detectors. Our technique shifts the focus of the detection of security smells from their \emph{syntax}---the domain of regular expressions and grammars---to their semantics. In particular,  \emph{semantics} here is meant from the statistical perspective of Natural Language Processing (NLP), assuming the \emph{distributional hypothesis}~\cite{Harris1954,Firth1957}: two words share a similar meaning if they are likely to occur together in similar contexts.
	
	We compare the performance of \tool against the state-of-the-art regex-based detector \glitch, as well as against three zero-shot Large Language Models (LLMs), namely Claude Sonnet 4.6 and Fable 5, and Mistral 7b. \tool significantly outperforms \glitch and Mistral 7b on F1 and precision, and its recall is statistically indistinguishable from that of Sonnet 4.6 and Fable 5, meaning it misses approximately as few real secrets as they do, at a negligible inference cost and without transmitting any configuration data to a third-party service. Further, to assess the flexibility of \tool with respect to \glitch, we perform an ablation study in which we progressively withdraw keywords from the supervising ruleset. With all 38 keywords withdrawn, \glitch collapses by construction to an F1 of 0.00, whereas \tool, retrained on the 46 positive examples that survive the removal, retains an F1 of $0.287$ at a precision that never leaves $[0.783, 0.868]$.
	
	This empirical evidence indicates that \tool is a practical alternative to both regex-based and LLM-based detection, not because it is uniformly more accurate than either, but because of the trade-offs it achieves on the properties that matter for real-world deployment. Against \glitch, \tool replaces a hand-written ruleset with a classifier over key names, so that a shrinking or outdated keyword list narrows what it can detect without ever silencing it entirely, a property the ablation study confirms directly. Against zero-shot LLMs, \tool trades a moderate loss in precision for recall that matches two frontier models, at a fraction of their inference cost, with fully deterministic predictions, and without transmitting any configuration data to a third party. \tool is therefore best understood not as a strictly more accurate detector, but as a more deployable one.
	
	In summary, we make the following contributions:
	
	\begin{itemize}
		\item We propose a novel approach to detecting hardcoded secrets in Infrastructure as Code (IaC) files by classifying configuration keys through the distributional semantics of their names, rather than matching them against a fixed keyword list.
		\item We implement \tool, a lightweight and deterministic classifier for Ansible playbooks that generalizes to secret-bearing key names never seen during training, while remaining fully interpretable and cheap enough to run on every commit.
		\item Through a statistically rigorous comparison against the state-of-the-art rule-based detector \glitch and three zero-shot LLMs, we show that \tool's recall is indistinguishable from that of two frontier LLMs, at a fraction of their inference cost and without any dependency on third-party infrastructure.
		\item We conduct a keyword-erosion ablation showing that \tool's advantage over \glitch does not rest on a better-curated vocabulary: as the shared keyword list is progressively withdrawn, \glitch's detection collapses entirely, whereas \tool continues to recognise secrets sharing no keyword with its training data.
	\end{itemize}
	
	\section{Background \& Motivation}
	\label{sec:motivation}
	
	This section provides background information about Infrastructure as Code (IaC), particularly regarding the structure of Ansible files and their related security 
	smells.
	
	\begin{figure}
		\begin{lstlisting}[style=yaml, caption = {Ansible playbook example}, label=lst:example_ansible]
			---
			- name: @Perform a request and then verify@ @connection to MySQL@
			tasks:  
			# This task does not work, fix it!!!
			- name: @Verify connection to MySQL database@  
			mysql_db:
			user: @"root"@
			user_credential: @"ChangeThisPassword"@
			name: @"clients"@
			state: @present@
		\end{lstlisting}
	\end{figure}
	
	\subsection{Ansible Files}
	Ansible is an open-source automation tool that simplifies the process of IT orchestration, configuration management, and application deployment~\cite{ansible}. In particular, Ansible uses the YAML language to define automation tasks, variables, and handlers in files called \emph{playbooks}. Listing~\ref{lst:example_ansible} shows 
	an example of an Ansible file. The three main components are the following:
	
	\begin{description}
		\item[Comments:] Identified by \#, they make code development and debugging more effective. In the example, there is only the comment: \texttt{This task does not work, fix it!!!}.
		\item[Keywords:] These are fundamental components within Ansible files, specifying actions or system characteristics. Considering the snippet \texttt{name: Verify connection to\\ MySQL database} in the example, the keyword is \texttt{name}, which sets the following task's name.
		\item[Values:] These are the attributes associated to the keywords, defining parameters or contents. Following the above example, \texttt{Verify connection to MySQL database} is the value for the name given to that specific task.
	\end{description}
	
	Ansible features an agentless architecture, meaning that it runs only on the control nodes, while managed nodes do not require a specific application to be installed~\cite{ansible}. As such, Ansible can be quickly set up and requires minimal overhead to manage. We adopted Ansible as the testing language for our tool because it is the platform targeted by the majority of the empirical work this paper builds on, including the security smell taxonomies of Rahman \textit{et al.}~\cite{Rahman2019,rahman2021slac}, the regex-based analyzer \glitch~\cite{saavedra2023polyglot}, and the parameter-sensitivity oracle of Opdebeeck \textit{et al.}~\cite{opdebeeck2025smelling}.
	
	\subsection{Security Weaknesses in Ansible Files}
	The great versatility of Ansible also bears some pitfalls from a security standpoint. In particular, Rahman \textit{et al.}~\cite{Rahman2019} identified seven classes of \emph{security smells} in IaC configuration files. Security smells are defined as specific coding patterns that indicate security weaknesses. More specifically, the risk associated with each security smell category is derived from a corresponding CWE~\cite{cwe}.
	
	For all three components described in the previous section, we can identify at least one weakness each. According to Rahman \textit{et al.} ~\cite{Rahman2019}, the \textbf{Values} component is susceptible to most potential weaknesses, including: \textit{Invalid IP Address}, \textit{HTTP Without TLS}, and \textit{Weak Cryptographic Algorithms}. \textit{Suspicious Comments} refers to the \textbf{Comments} component. Finally, the \textbf{Keywords} component is associated with one specific weakness, namely \textit{Hardcoded Secrets}. We briefly examine each of these weaknesses below.
	
	\paragraph{Invalid IP Address.} The use of 0.0.0.0 is considered unsafe because it exposes the component to all network interfaces, thereby increasing the risk of unauthorized access~\cite{mutaf99}.
	\paragraph{HTTP Without TLS} Using HTTP without TLS exposes data to interception and tampering since the communication is not encrypted, compromising confidentiality and integrity. In particular, an HTTP connection is vulnerable to \emph{man-in-the-middle} attacks~\cite{ristic2014}.
	\paragraph{Weak Cryptographic Algorithms.} Outdated or weak cryptographic primitives can make data susceptible to cryptanalytic attacks, undermining security. Notable examples include the use of obsolete hash functions such as SHA-1, for which collision attacks have been found~\cite{StevensBKAM17}, or cipher suites that do not support the \emph{perfect forward secrecy} property~\cite{Gunther89}.
	\paragraph{Suspicious Comments.} Comments in the code that include sensitive information or indicate the presence of security issues can provide attackers with insights into potential weaknesses. More specifically, a comment is considered to be suspicious when it contains certain keywords such as ``TODO''. Although they might not refer to a specific vulnerability or weakness, they still indicate an issue about the system~\cite{StoreyRBMS08}.
	\paragraph{Hardcoded Secrets.} Storing sensitive information like passwords or API keys directly in the source code makes them easy targets for extraction and misuse, leading to potential breaches. From a practical detection perspective, the classes {\itshape Empty password} and {\itshape Admin by default} reported in the taxonomy of~\cite{Rahman2019} are also specific instances of hardcoded secrets. The latter, in particular, can lead to a violation of the~\emph{principle of least privilege}~\cite{SaltzerS75}.
	
	\subsection{Motivation}
	
	The five weaknesses described above are not equally amenable to regular expression-based detection. \textit{Invalid IP Address}, \textit{HTTP Without TLS}, and \textit{Weak Cryptographic Algorithms} share a convenient property: the set of strings that expose them is small, stable, and known in advance. Binding to all interfaces means the literal \texttt{0.0.0.0}; an unencrypted endpoint is identified by the \texttt{http://} prefix; and a weak primitive belongs to a finite list of deprecated algorithms that changes only when the cryptographic community deprecates a new one. 
	
	For these smells, a regular expression is not a heuristic: it is an exact specification, and the tools discussed in Section~\ref{sec:related} detect them reliably. \textit{Suspicious Comments} sits between these two extremes: it is commonly detected by matching conventional markers such as \texttt{TODO} or \texttt{FIXME}, yet a comment that warns about test credentials left in place carries the same signal without containing any of them. On the other hand, in this work we focus on \textit{Hardcoded Secrets}, the smell for which the gap between the pattern and the underlying concept is the widest; we return to \textit{Suspicious Comments} in Section~\ref{sec:conclusion} as an extension of the same idea, to be explored in future research.
	
	The difficulty with \textit{Hardcoded Secrets} is that the weakness resides in the \textbf{Keywords} component, and the name of a keyword is chosen freely by whoever writes the playbook. Consider Listing~\ref{lst:example_ansible}: the value \texttt{"ChangeThisPassword"} is assigned to the key \texttt{user\_credential}. A detector matching the term \texttt{password} against key names, as regex-based tools do, finds no match, even though the secret is in plain sight. Common variations of the same key such as \texttt{pwd}, \texttt{passwd}, \texttt{db\_pass}, \texttt{auth\_token}, or \texttt{secret}would defeat it just as easily. The space of admissible key names is therefore unbounded, and no finite list of patterns can enumerate it.
	
	The practical consequence is a maintenance burden without a clear boundary. Every newly observed naming variant requires a new regex, written by hand by someone who first had to encounter the variant; and because the target set is unbounded, the coverage attained at any given moment cannot be measured.
	
	What distinguishes \texttt{user\_credential} from \texttt{abr\_type} is not how either is spelled, but the role it plays: the former appears where secrets appear, alongside \texttt{user} and \texttt{login}, in tasks that authenticate against a service. This observation suggests characterising key names by the contexts in which they co-occur rather than by their surface form, following the statistical notion of distributional semantics adopted in Natural Language Processing, so that keys never seen during development can still be recognised through their resemblance to those that were. Section~\ref{sec:approach} builds \tool following this idea.
	
	\section{Approach}
	\label{sec:approach}
	
	\begin{figure}[t]
		\centering
		\makebox[\textwidth][c]{\includegraphics[width=1.3\textwidth]{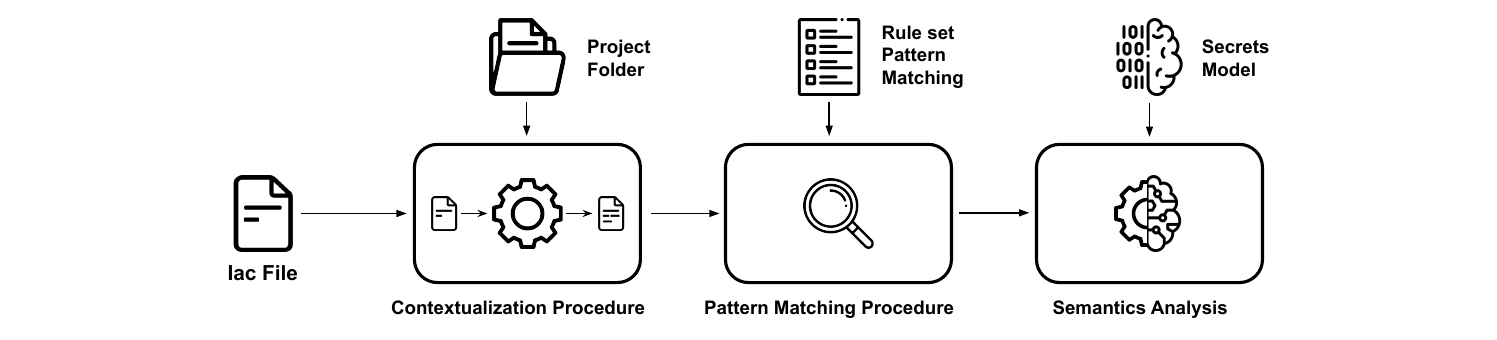}}
		\caption{Overview of the \tool detection pipeline.}
		\label{fig:pipeline}
	\end{figure}
	
	This section presents \tool. We first delimit the problem by stating the adversary we defend against and, consequently, what counts as a hardcoded secret worth reporting Section~\ref{sec:threat-model}). We then describe the detection pipeline sketched in Figure \ref{fig:pipeline}, which analyses a project in three phases (Section~\ref{sec:pipeline}): contextualization resolves variable references across the project folder, pattern matching dispatches the syntactically decidable smells to regular expressions, and semantic analysis submits the remaining key names to a learned classifier.
	
	\subsection{Threat Model}
	\label{sec:threat-model}
	We consider an adversary who obtains read access to a single checkout of the source of an infrastructure project, without the ability to execute it, to observe its runtime environment, or to inspect its version-control history beyond that checkout. This captures a broad range of realistic situations: for example, a repository published or forked publicly, a collaborator whose access exceeds what the deployment itself would grant, an archive recovered from a breached development host, or a dependency pulled into a supply chain. In each of them, the adversary only sees what is committed to the snapshot in hand; we do not model an adversary who mines earlier commits for material later removed from the tree, a complementary threat already addressed by value-based history scanners~\cite{meli2019git}.
	
	The asset at risk is any credential that is recoverable from a key-value assignment in the committed text, such as a password, an API token, or a private key, and whose reuse grants access to a live system. The adversary's goal is to recover such a credential; ours is to detect it before publication.
	
	This adversary and asset definition delimit the problem in three ways that we adopt as design constraints. First, a value that is \emph{not} literally present in the source is outside the threat model: a reference resolved from the environment, an earlier task, or a binding outside the scanned project exposes nothing to an adversary who can only read the code, so \tool reports such pairs as safe by construction (Section~\ref{sec:pipeline}). Second, we do not attempt to establish whether a detected credential is still valid or which system it unlocks; validity is not observable from the source, and a stale credential remains a defect worth reporting. Third, we assume key names are chosen for legibility rather than to evade a detector; an adversary who also controls the playbook and deliberately picks non-suggestive key names is outside this threat model. We return on these two last assumptions in Section~\ref{sec:limitations}.
	
	\subsection{Detection Pipeline}
	\label{sec:pipeline}
	
	\begin{algorithm}[t]
		\caption{\tool$(P)$}
		\label{alg:guard}
		\begin{algorithmic}[1]
			\State $\mathit{Pairs} \gets \textsc{Contextualize}(P)$
			\State $\mathit{Findings} \gets \emptyset$
			\For{each $(k, v, \mathit{status}) \in \mathit{Pairs}$}
			\If{$v$ matches a syntactic-smell pattern} \Comment{\S3.2.2}
			\State $\mathit{Findings} \gets \mathit{Findings} \cup \{(k, v, \textsc{syntactic})\}$
			\ElsIf{$k = \emptyset$ \textbf{or} $v = \emptyset$ \textbf{or} $v$ contains a brace}
			\State record $(k, v)$ as excluded, with the failing condition \Comment{audit trail}
			\Else
			\State $e \gets \textsc{Encode}(k)$ \Comment{frozen sentence transformer, standardized}
			\State $p \gets \sigma(w^\top e)$ \Comment{logistic regression}
			\If{$p \geq 0.40$}
			\State $\mathit{Findings} \gets \mathit{Findings} \cup \{(k, v, \textsc{semantic})\}$
			\EndIf
			\EndIf
			\EndFor
			\State \Return $\mathit{Findings}$
		\end{algorithmic}
	\end{algorithm}
	
	\tool analyses a project in three phases: contextualization, pattern matching, and semantic analysis.
	
	\subsubsection{Contextualization}
	Ansible denotes a variable reference by enclosing a name in double braces (\texttt{\{\{\,variableName\,\}\}}). A secret defined in one file and referenced in another would escape a file-local analysis, so \tool first resolves such references across the project. A first scan over every YAML file collects the referenced names, discarding those containing a space, bracket, dot, or pipe, since these denote filters or attribute accesses whose result is not statically determinable. A second scan records, for each collected name occurring as a key, the corresponding value, again excluding values that are themselves expressions. Ansible resolves a name through a precedence order that depends on the inventory and on the invocation, and that is therefore not recoverable from the source alone; rather than approximating it, \tool retains every binding of a name. A reference is replaced by each of its bindings in turn, and the pair is reported if any substitution matches. The resulting over-approximation is deliberate: in a security setting a missed secret is more costly than a spurious report, and committing to a single binding would make the outcome depend on the traversal order rather than on the project. Further, resolution is applied once instead of being iterated, so a reference whose binding is itself a reference remains unresolved.
	
	References that remain unresolved are treated as safe, for a twofold reason. First, a name that is never bound anywhere in the project is supplied by the environment or produced at runtime and is not recoverable from the source. Second, a name that is bound only to values \tool declines to substitute, an expression or a further reference, is excluded because of the analysis instead of the threat model. In both cases, \tool leaves the enclosing value unresolved and excludes the pair from further analysis, so that the extent of unresolved references on a given project remains visible.
	
	\subsubsection{Pattern matching}
	Each line is split at the first colon into a key and a value, and the value is matched against regular expressions covering the three smells whose definition is purely
	syntactic: \emph{invalid IP address binding}, through the unspecified address \texttt{0.0.0.0}, guarded by lookaround assertions so that longer dotted sequences such
	as \texttt{10.0.0.0} do not match; \emph{use of HTTP without TLS}, through the \texttt{http://} scheme, with loopback addresses allowlisted as they are not exposed to
	interception; and \emph{use of weak cryptographic algorithms}, through the primitives MD5, SHA-1, and RC4. We retain the list of primitives used by \glitch for comparability;
	extending it amounts to adding identifiers.
	
	\subsubsection{Semantic analysis}
	A pair reaches semantic analysis when no regular expression matches it, key and value are both non-empty, and the value contains no brace, with the last condition excluding unresolved references. Pairs failing any of these conditions are recorded with the condition they failed, so that the behaviour of \tool on a project can be audited. Each candidate key is encoded through a frozen sentence transformer\footnote{\texttt{sentence-transformers/all-mpnet-base-v2}}~\cite{song2020mpnet, reimers2019sbert} and standardised per dimension, with statistics estimated on the keys used for fitting.
	
	Classification is performed by an $\ell_2$-regularised logistic regression model ($C = 0.01$, no class weighting); a key is reported as a hardcoded secret when the predicted probability reaches $0.40$. This choice reflects two independent considerations: first, we evaluated alternative classifiers over the same representation, namely kNN, random forest, and two graph-based semi-supervised methods (label propagation and label spreading); logistic regression consistently achieved the highest median F1, precision, and recall among these candidates across 30 paired runs. Second, logistic regression is also the simplest and most transparent of the candidates evaluated: because the representation already carries the semantic burden, a linear decision rule over it suffices, keeping the detector deterministic, inspectable, and cheap enough to run on every commit. The encoder and both values were selected as described in Section~\ref{sec:tuning}, which also reports the sensitivity of \tool to the threshold.
	
	\subsubsection{Example}
	We illustrate the pipeline of Algorithm~\ref{alg:guard} on the running example of Listing~\ref{lst:example_ansible}, which contains no variable reference and therefore passes unchanged through contextualization. Pattern matching then inspects every pair against the three syntactic-smell patterns of Section~\ref{sec:pipeline}: none of the values in the listing matches the unspecified address, the \texttt{http://} scheme, or a weak cryptographic primitive, so all six non-empty pairs reach semantic analysis, three of them sharing the key \texttt{name} (the play's own name, the task's name, and the \texttt{mysql\_db} module's database name), alongside \texttt{user}, \texttt{user\_credential}, and \texttt{state}. Each key is encoded independently of its value and scored by the logistic regression classifier, so the decision for \texttt{user\_credential} rests on the same semantic representation of the key name that motivates \tool in Section~\ref{sec:motivation}, rather than on the literal value \texttt{"ChangeThisPassword"} it happens to carry. A rule-based detector matching only the literal term \texttt{password} against key names, as \glitch does, would miss this pair entirely, since neither \texttt{user\_credential} nor any of its siblings contains that term.
	
	\section{Evaluation}
	\label{sec:evaluation}
	To validate our approach, we conducted a set of three experiments. First, we performed a tuning phase to select \tool's configuration to be used in the subsequent experiments. Then, we compared \tool against four baselines, namely the regex-based detector \glitch and three zero-shot LLMs; Finally, we conducted a robustness experiment to assess \tool's ability to generalize to previously unseen key names while removing terms from \glitch's keyword list. In the remainder of this section, we first describe the dataset and experimental setup, then present and discuss the results of each experiment in detail.
	
	\subsection{Dataset}
	\label{sec:dataset}
	\subsubsection{Ground truth source}
	We do not construct an annotated dataset from scratch. Our starting point is the ground truth released by Opdebeeck et al.~\cite{opdebeeck2025smelling}. Ansible modules are the reusable units a playbook task invokes to perform an action, for instance creating a database or provisioning a cloud instance; each module accepts a fixed set of named arguments, or \emph{parameters}, declared by the module's author in its specification (e.g., a \texttt{mysql\_db} module might declare parameters such as \texttt{login\_host}, \texttt{user}, and \texttt{password}). A parameter's name is what we call a keyword in Section~\ref{sec:motivation}, once it appears as a key in a playbook. For each parameter, a module author may additionally declare, in the module's own specification, whether Ansible should suppress its value from execution logs (\texttt{no\_log = True}) because the value may be sensitive, explicitly declare that it need not be suppressed (\texttt{no\_log = False}), or leave the parameter without any such declaration at all; we refer to this author-set flag as the parameter's \texttt{no\_log} designation.
	
	Opdebeeck et al.~\cite{opdebeeck2025smelling} derive \emph{parameter sensitivity}, i.e. whether a given parameter is meant to carry secret data, from these designations. This is a developer-declared, machine-readable signal in place of a post-hoc annotation by researchers. It is also independent of any detector evaluated in this paper, including \glitch: these designations were fixed by module authors before, and without reference to any of the methods we compare in Section~\ref{sec:comparison-results}. Their \emph{oracle}, the labeled reference dataset against which \tool and the baselines are evaluated, covers $177{,}905$ parameters extracted from $10{,}102$ modules in $142$ Ansible Galaxy collections, of which $16{,}509$ parameters are explicitly secret (\texttt{no\_log = True}) and $1{,}213$ are explicitly non-secret (\texttt{no\_log = False}); the remaining parameters carry no designation at all.
	
	\subsubsection{Leaf-key projection}
	Remark that the unit of analysis of Opdebeeck et al.~\cite{opdebeeck2025smelling} differs from ours, and the distinction matters for how our results should be read. In particular, the authors of~\cite{opdebeeck2025smelling} classify a \emph{module parameter} together with its natural-language documentation and its declared type, a setting in which a fine-tuned language model reaches near-perfect accuracy (Section~\ref{sec:related}). \tool operates one level down, on the key of a key--value assignment as it appears in an infrastructure script, where neither documentation nor type declaration is available and the identifier is the only signal. We therefore project the oracle onto \emph{leaf keys}: the last dot-separated component of a parameter name. In this way, for instance, \texttt{database.connection.password} and \texttt{smtp.password} both reduce to \texttt{password}. This projection makes the oracle applicable to our setting, although it introduces possible conflicts: a leaf key occurring in several modules may be sensitive in some and benign in others, and \tool must commit to a single decision without the context that would resolve the ambiguity.
	
	\subsubsection{Label construction}
	We resolve such conflicts in favour of sensitivity: a leaf is labeled positive if \emph{any} of its occurrences is marked \texttt{no\_log = True}, and negative only if all of its designated occurrences are marked \texttt{no\_log = False}. This follows from the threat model rather than from the data. A key name that accepts secret values in even one module is a name developers demonstrably use for secrets, and a detector that stays silent on it wherever else it appears trades a missed credential for a marginal gain in precision. The rule is also less permissive in practice than it sounds: $632$ of the $658$ positive leaves have all of their designated occurrences marked secret, leaving $26$ leaves with mixed designations across their occurrences; among those $26$, a majority-vote rule would have assigned a different (negative) label to at most $10$. Restricting training to designated leaves alone would leave the negative class both small and unrepresentative: explicit \texttt{no\_log = False} designations are typically added to silence a static check that Ansible runs over module source code, which flags any parameter whose name superficially resembles a secret (e.g., containing \texttt{password}) so that its author can confirm the value need not be suppressed; the designated-negative class therefore over-represents keys that merely resemble secrets. We additionally promote to the negative class every non-designated leaf occurring at least three times in the corpus, on the assumption that a recurring key that no module author ever marked as sensitive is benign; these leaves are flagged so that any result can be recomputed without them. Because this rule manufactures labels, we measured its error rate rather than assuming it: a uniform random sample of $200$ promoted leaves (seed $42$, covering $6{,}223$ occurrences) was reviewed manually against the annotation codebook used by Opdebeeck et al.~\cite{opdebeeck2025smelling} to construct their oracle, and one leaf, \texttt{ssl\_key}, was found to be secret-bearing, giving an error rate of $0.50\%$. The final dataset comprises $31{,}486$ unique leaves: $5{,}643$ labeled ($658$ positive and $4{,}985$ negative, of which $201$ are designated and $4{,}784$ promoted) and $25{,}843$ left unlabeled for the semi-supervised methods.
	
	\subsection{Model Configuration}
	\label{sec:tuning}
	
	\begin{table}
		\centering
		\caption{Encoder and class-weighting selection. $C^\star$ is the inverse regularization strength maximizing average precision (AP) over 30 resampling seeds; $F_1$ is reported on the positive class at $C^\star$ (threshold 0.5); SDs $\leq 0.05$ throughout.}
		\label{tab:sweep}
		\begin{tabular*}{\textwidth}{@{\extracolsep\fill}llccc@{}}
			\toprule
			Enc. & CW & $C^\star$ & AP & $F_1$ \\
			\midrule
			mpnet & none & 0.01 & \textbf{.810} & \textbf{.734} \\
			& \texttt{bal} & 0.01 & .794 & .722 \\
			MiniLM & none & 0.01 & .793 & .727 \\
			& \texttt{bal} & 0.03 & .777 & .700 \\
			GloVe & none & 0.01 & .134 & .011 \\
			& \texttt{bal} & 0.01 & .134 & .232 \\
			\bottomrule
		\end{tabular*}
	\end{table}
	
	Before comparing \tool against the baselines, we configure its three free parameters: the sentence encoder, the regularisation strength $C$ of the logistic regression, and the decision threshold.
	
	We sweep three encoders, seven values of $C$ between $0.001$ and $1$, and the presence or absence of balanced class weighting, for a total of 42 configurations, and rank them by average precision (AP), a threshold-free summary of the precision--recall trade-off that lets the encoder and $C$ be chosen independently of the operating point. Table~\ref{tab:sweep} reports, for each encoder and class-weighting setting, the best-performing $C^\star$ and the resulting AP and $F_1$; the full 42-configuration sweep is available in the replication package. The best configuration pairs \texttt{all-mpnet-base-v2} with $C = 0.01$ and no class weighting, reaching an AP of $0.810 \pm 0.036$.
	
	Two observations concerning the sweep are in order. First, the choice is not delicate: \texttt{all-MiniLM-L6-v2} reaches an AP of $0.793$ at the same $C$, and across the range $C \in [0.003, 0.03]$ the differences are smaller than one standard deviation, so neither the encoder nor the regularisation strength sits on a sharp optimum. Second, the choice is not arbitrary either: as a check, we also swept static GloVe embeddings of the same key names, which collapses AP to $0.134$, close to the prevalence of the positive class; the elevated $F_1$ GloVe still reaches under balanced weighting (Table~\ref{tab:sweep}) is an artifact of predicting the positive class for almost every key, not of any signal in the representation. What carries the signal is therefore not the fact that key names are embedded, but that they are embedded by a model that places a name near those it occurs alongside. Balanced class weighting, which we do not adopt, moves the classifier along the same trade-off the threshold controls: at the selected encoder and value of $C$ it raises recall from $0.697$ to $0.873$ while precision falls from $0.779$ to $0.618$.
	
	With the encoder and $C$ fixed, we sweep the decision threshold from $0.05$ to $0.95$. F1 varies by less than $0.004$ over the interval $[0.25, 0.45]$, so the threshold is effectively free within that band and determines the operating point rather than the quality of the classifier: recall falls from $0.833$ to $0.724$ across it while precision rises from $0.688$ to $0.788$. Outside the band the trade-off becomes steep in both directions, from a precision of $0.442$ at a threshold of $0.05$ to a recall of $0.145$ at $0.95$. We adopt $0.40$, the value that maximises F1 within the plateau, where precision and recall are close to balanced ($0.764$ and $0.749$ respectively); the threat model of Section~\ref{sec:threat-model} would favour the lower end of the band, and any threshold down to $0.25$ trades precision for recall at essentially unchanged F1.
	
	Finally, we confirm the selected configuration over 30 random train/test splits, obtaining an F1 of $0.756 \pm 0.027$ (precision $0.764 \pm 0.036$, recall $0.749 \pm 0.035$, AP $0.814 \pm 0.032$). The agreement with the AP measured during the tuning phase indicates that the sweep did not overfit the configuration to the data on which it was performed. These are the settings used in every experiment that follows, and they are held fixed throughout.
	
	\subsection{Comparison Results}
	\label{sec:comparison-results}
	We compare \tool, fixed to its selected logistic regression configuration ($C=0.01$, threshold $0.40$; see Section~\ref{sec:tuning}), against four baselines not based on the \tool framework: \glitch, the state-of-the-art misconfiguration detector for Ansible files based on regular expressions~\cite{saavedra2023polyglot}, and three large language models used in a zero-shot classification setting, namely \emph{Sonnet~4.6}, \emph{Fable~5} and \emph{Mistral~7B}.
	
	For each of the five methods we collected 30 paired runs, using an identical set of 30 random seeds across all methods. This yields a repeated-measures design instead of a set of independent samples. Therefore, we evaluate differences in F1, precision, and recall using the following statistical approach. First, we run a \emph{Friedman test}~\cite{friedman37}, to test the null hypothesis that there are no significant differences among the performance of all five methods on a given metric. When the Friedman test rejects this hypothesis, we proceed to pairwise comparisons using the \emph{Wilcoxon signed-rank test}~\cite{wilcoxon45} for each of the $\binom{5}{2}=10$ method pairs, correcting for multiple comparisons using the Holm-Bonferroni method~\cite{holm79}. Finally, we report effect sizes using the matched-pairs rank-biserial correlation coefficient $r$ for each pairwise comparison~\cite{cureton56}, alongside the Holm-corrected $p$-values, and adopt a significance level of $\alpha = 0.05$ throughout. In addition, to visualize the overall ranking of all five methods at once, we compute a \emph{Nemenyi post-hoc test}~\cite{nemenyi63} and summarize it using a Critical Difference (CD) diagram~\cite{demsar06}, which ranks methods by average rank across runs and connects methods that are not statistically distinguishable according to the Nemenyi test. We note that the Nemenyi test is more conservative than the Holm-corrected Wilcoxon signed-rank test when comparing several groups simultaneously; we therefore rely on the Wilcoxon signed-rank test for the specific pairwise significance claims discussed below and in Table~\ref{tab:guard_comparison_summary}, and use the CD diagrams (Nemenyi) only as a complementary visualization of the overall ranking structure.
	
\begin{figure}[!tb]
		\centering
		\includegraphics[width=0.62\textwidth]{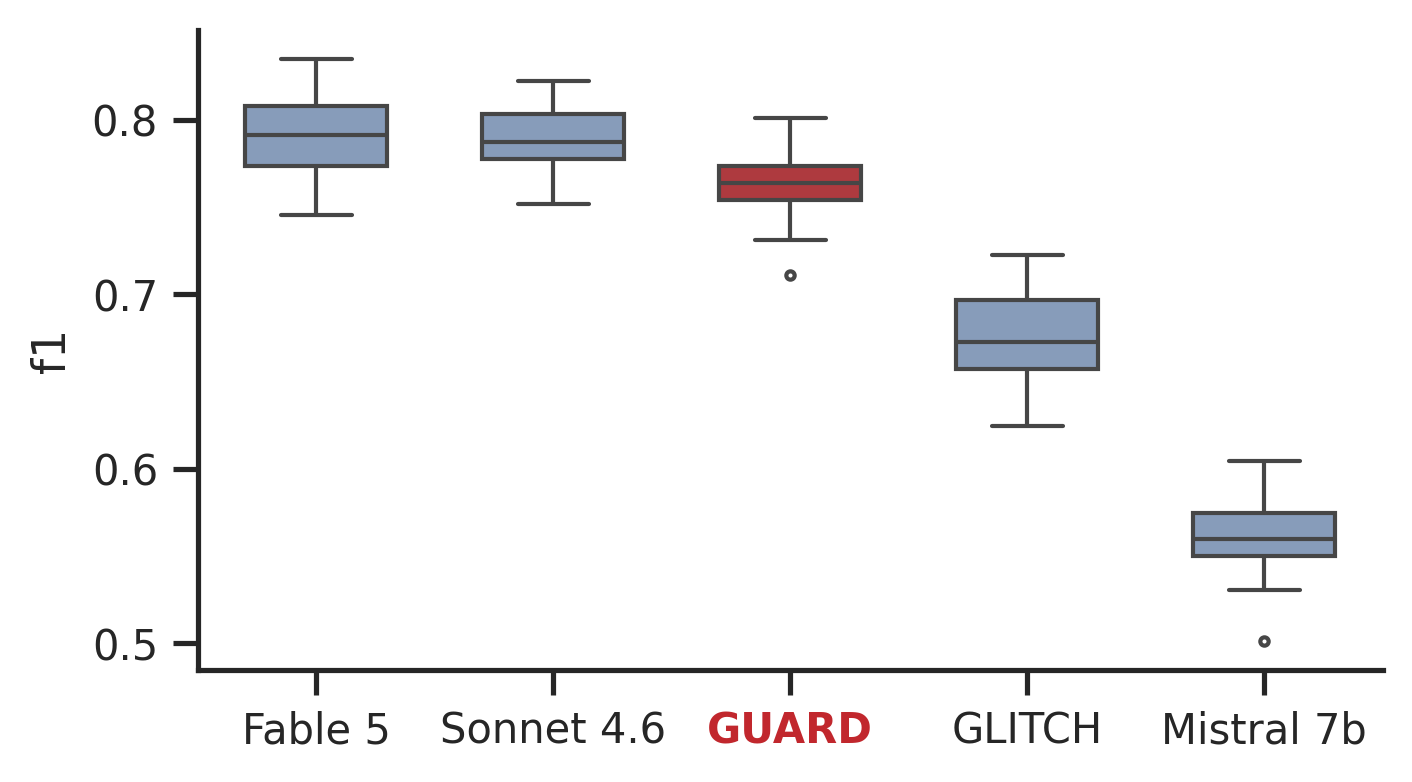}
		\caption{Distribution of F1 across the 30 paired runs.}
		\label{fig:boxplot-f1}
	\end{figure}

\begin{figure}[!tb]
		\centering
		\includegraphics[width=0.62\textwidth]{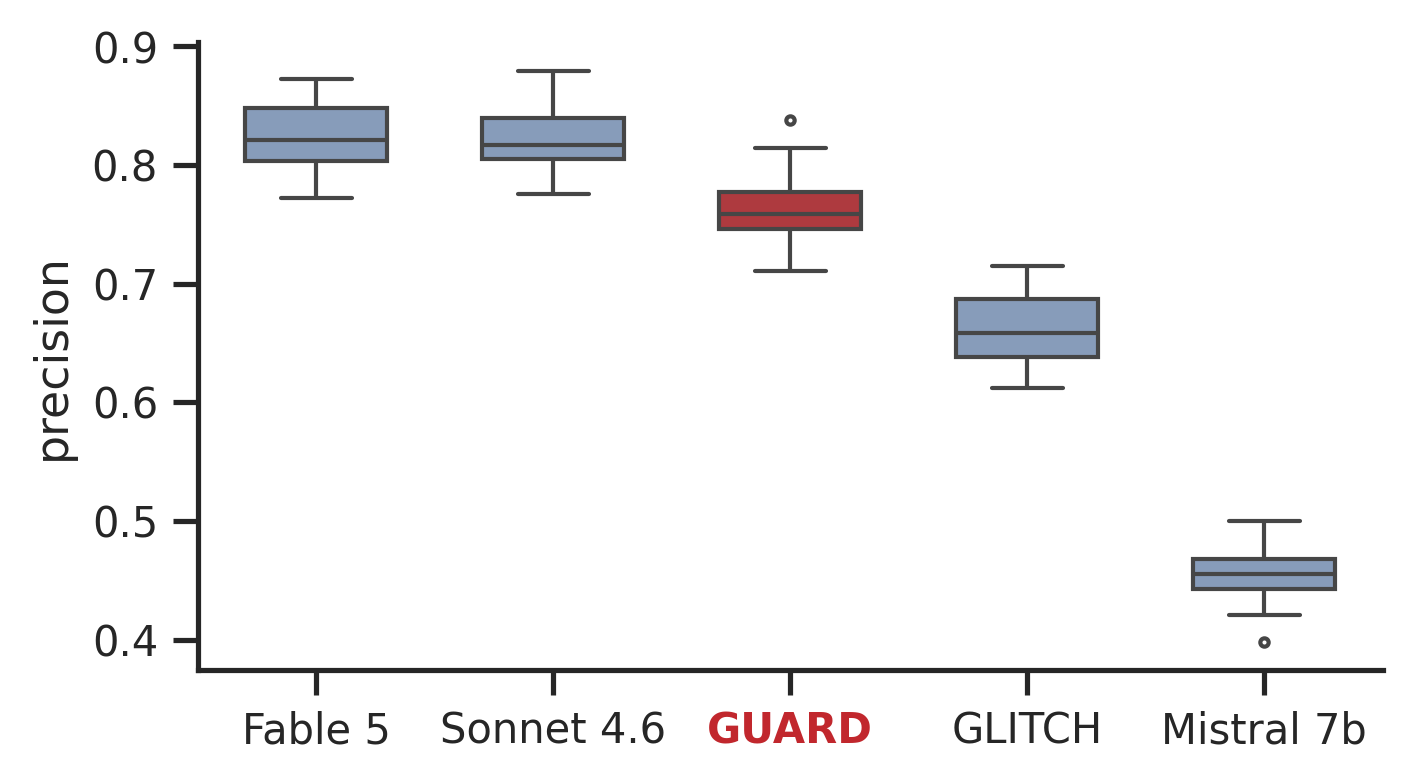}
		\caption{Distribution of precision across the 30 paired runs.}
		\label{fig:boxplot-precision}
	\end{figure}

\begin{figure}[!tb]
		\centering
		\includegraphics[width=0.62\textwidth]{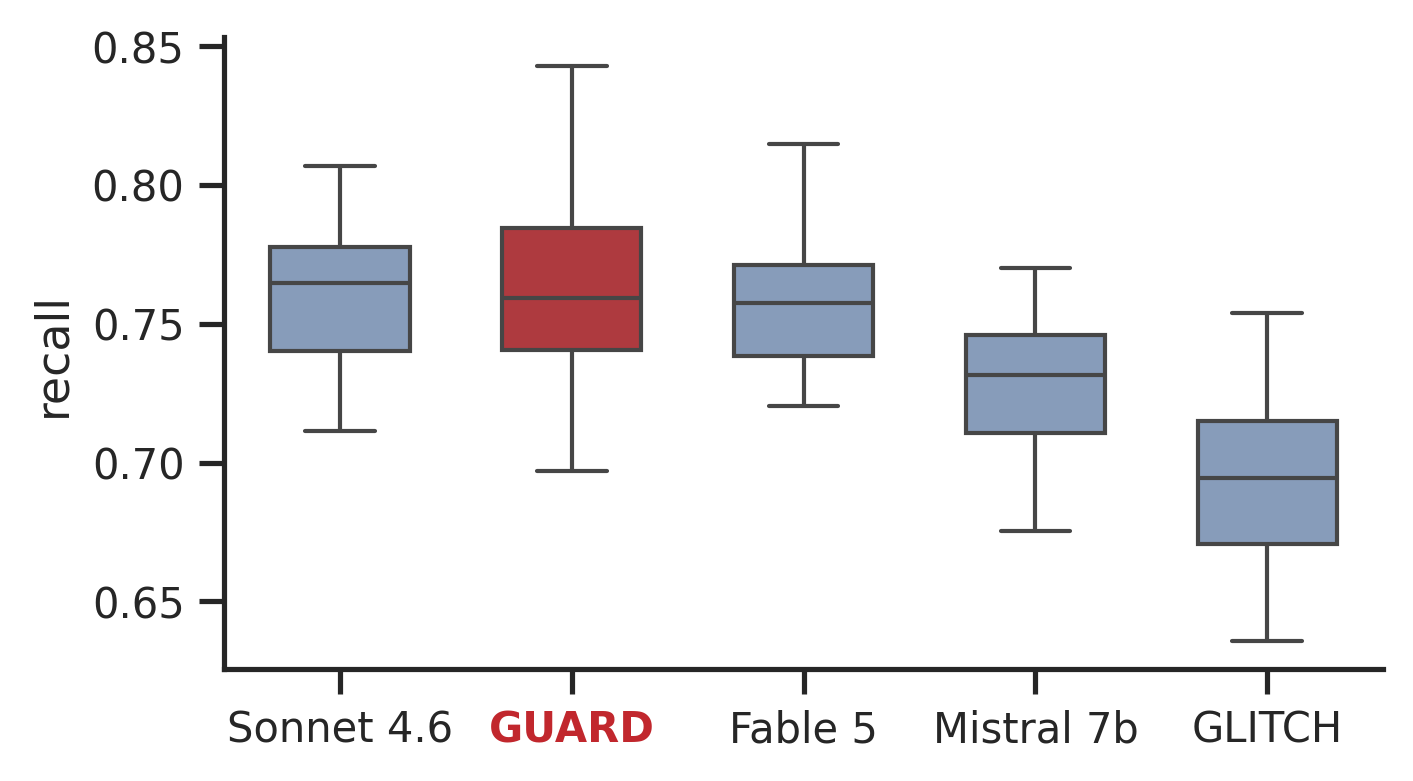}
		\caption{Distribution of recall across the 30 paired runs.}
		\label{fig:boxplot-recall}
	\end{figure}

	Figures~\ref{fig:boxplot-f1}--\ref{fig:boxplot-recall} show the boxplots for the distributions of F1, precision, and recall across the 30 runs for each method, with \tool highlighted.
	The Friedman test rejects the null hypothesis of equal performance for all three metrics (F1: $\chi^2(4) = 108.67$, $p = 1.40 \times 10^{-22}$; precision: $\chi^2(4) = 114.03$, $p = 1.01 \times 10^{-23}$; recall: $\chi^2(4) = 69.34$, $p = 3.14 \times 10^{-14}$), confirming that the observed differences between methods are unlikely to be due to chance.
	
\begin{figure}[!tb]
		\centering
		\includegraphics[width=0.72\textwidth]{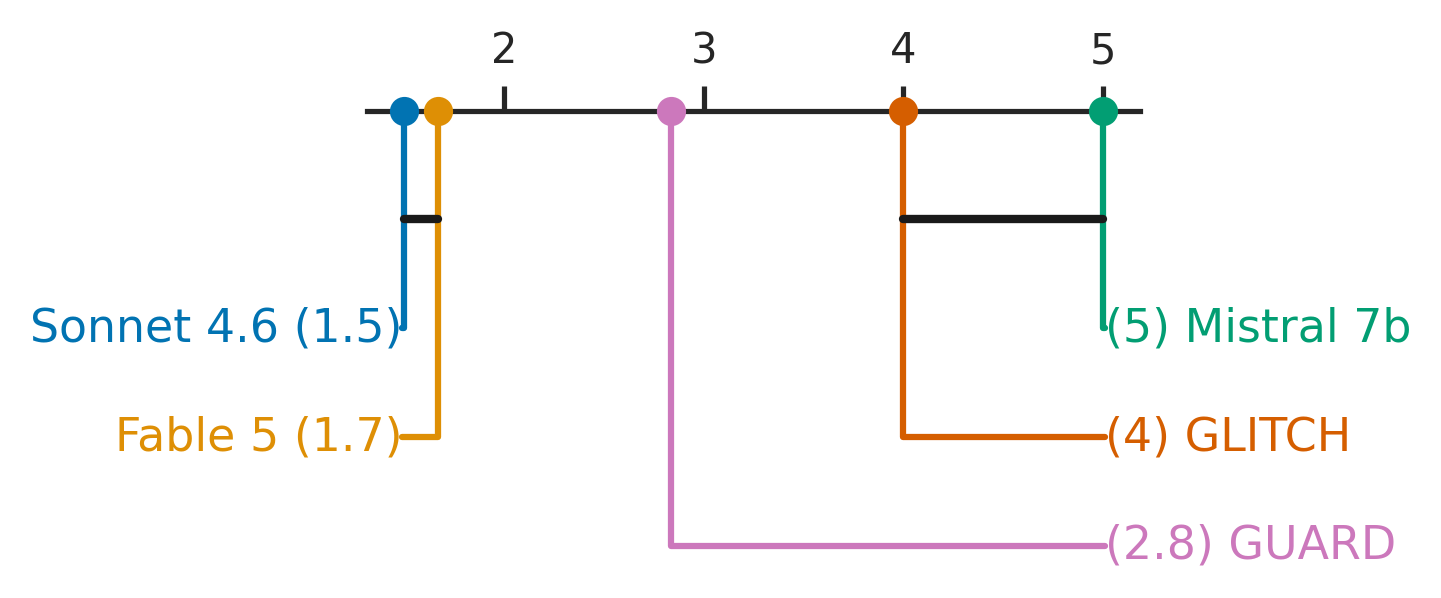}
		\caption{Critical Difference diagram for F1 (Nemenyi test, $\alpha=0.05$).}
		\label{fig:cd-f1}
	\end{figure}

\begin{figure}[!tb]
		\centering
		\includegraphics[width=0.72\textwidth]{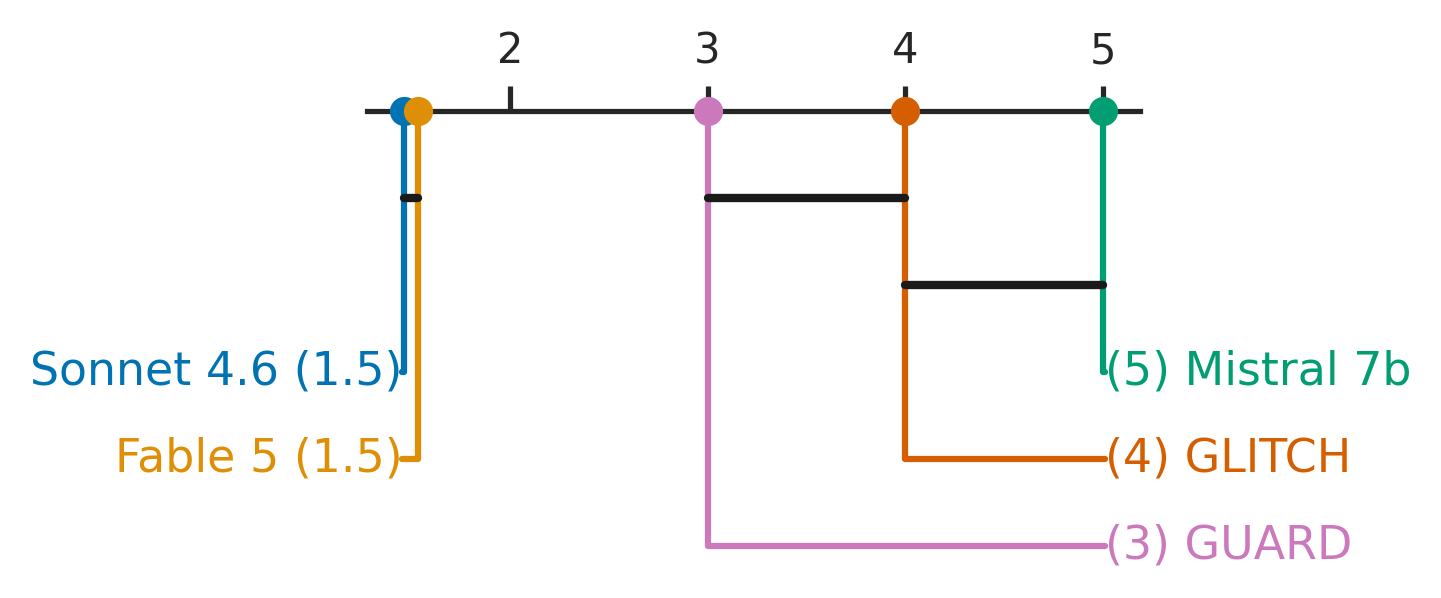}
		\caption{Critical Difference diagram for precision (Nemenyi test, $\alpha=0.05$).}
		\label{fig:cd-precision}
	\end{figure}

\begin{figure}[!tb]
		\centering
		\includegraphics[width=0.72\textwidth]{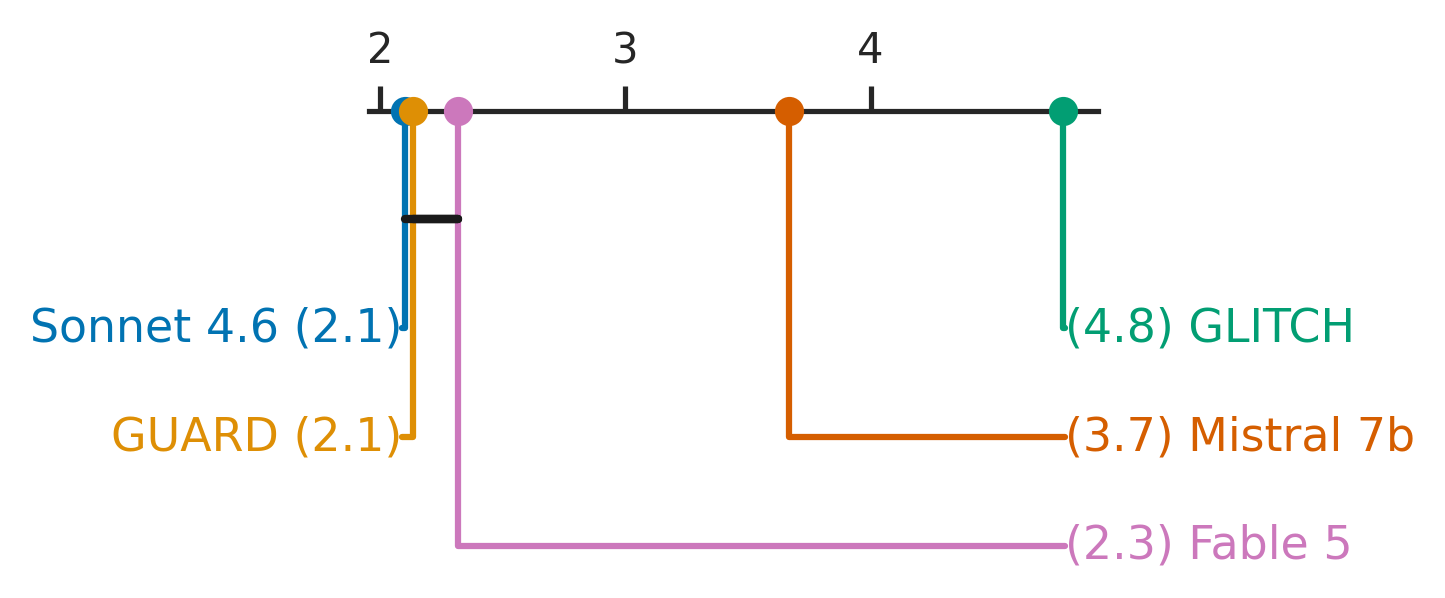}
		\caption{Critical Difference diagram for recall (Nemenyi test, $\alpha=0.05$).}
		\label{fig:cd-recall}
	\end{figure}

	Figures~\ref{fig:cd-f1}--\ref{fig:cd-recall} show the CD diagrams for F1, precision, and recall; Table~\ref{tab:guard_comparison_summary} reports the corresponding median scores, average ranks, and significance relative to \tool (Wilcoxon signed-rank test, Holm-corrected).
	\begin{table}[htbp]
		\centering
		\caption{Median score and average rank per method over 30 paired runs, sorted by F1 rank. $^{\dagger}$: not significantly different from \tool.}
		\label{tab:guard_comparison_summary}
		\begin{tabular*}{\textwidth}{@{\extracolsep\fill}lcccccc@{}}
			\toprule
			Method & \multicolumn{2}{c}{F1} & \multicolumn{2}{c}{Precision} & \multicolumn{2}{c}{Recall} \\
			\cmidrule(lr){2-3}\cmidrule(lr){4-5}\cmidrule(lr){6-7}
			& Median & Rank & Median & Rank & Median & Rank \\
			\midrule
			Sonnet 4.6 & 0.787 & 1.50 & 0.816 & 1.47 & 0.765$^{\dagger}$ & 2.10 \\
			Fable 5 & 0.791 & 1.67 & 0.821 & 1.53 & 0.758$^{\dagger}$ & 2.32 \\
			\emph{\tool} & 0.764 & 2.83 & 0.759 & 3.00 & 0.759 & 2.13 \\
			\glitch & 0.673 & 4.00 & 0.658 & 4.00 & 0.695 & 4.78 \\
			Mistral 7B & 0.560 & 5.00 & 0.455 & 5.00 & 0.731 & 3.67 \\
			\bottomrule
		\end{tabular*}
	\end{table}
	On F1, Fable~5 and Sonnet~4.6 form a top tier that is not statistically distinguishable from one another ($p_{\mathrm{holm}} = 1.00$), while significantly outperforming all other methods. \tool ranks third overall and is statistically distinguishable from every other method: it performs significantly worse than the two LLMs ($p_{\mathrm{holm}} < 10^{-6}$ in both cases) but significantly better than \glitch and Mistral~7B ($p_{\mathrm{holm}} < 10^{-7}$ in both cases). The same pattern holds on precision, where \tool again outperforms both non-LLM baselines while trailing Fable~5 and Sonnet~4.6 significantly.
	
	On recall, however, the ranking changes: \tool is statistically indistinguishable from both Sonnet~4.6 ($p_{\mathrm{holm}} = 0.78$) and Fable~5 ($p_{\mathrm{holm}} = 0.78$), while significantly outperforming both \glitch and Mistral~7B ($p_{\mathrm{holm}} < 10^{-3}$ in both cases). This indicates that the difference observed on F1 is driven primarily by precision instead of recall: \tool misses approximately as few true positives as the two LLMs, but produces more false positives.
	
	Finally, Table~\ref{tab:effect-sizes} reports the effect size of every pairwise comparison alongside its Holm-corrected $p$-value: the rank-biserial correlation is close to $\pm 1$ for nearly all comparisons, indicating that the observed differences are not only statistically significant but also large and consistent across the 30 paired runs, with the exception of the two recall comparisons against Sonnet~4.6 and Fable~5, where the small, non-significant effect sizes confirm the recall parity discussed above.
	
	\begin{table}[htbp]
		\centering
		\caption{Pairwise comparisons of \tool against each baseline; $r>0$ favours \tool, $^{\dagger}$: not significant.}
		\label{tab:effect-sizes}
		\begin{tabular*}{\textwidth}{@{\extracolsep\fill}lrrrrrr@{}}
			\toprule
			& \multicolumn{2}{c}{F1} & \multicolumn{2}{c}{Precision} & \multicolumn{2}{c}{Recall} \\
			\cmidrule(lr){2-3}\cmidrule(lr){4-5}\cmidrule(lr){6-7}
			vs. & $p_{\mathrm{holm}}$ & $r$ & $p_{\mathrm{holm}}$ & $r$ & $p_{\mathrm{holm}}$ & $r$ \\
			\midrule
			Sonnet 4.6 & $<10^{-6}$ & $-0.98$ & $<10^{-7}$ & $-1.00$ & $0.78^{\dagger}$ & $0.10$ \\
			Fable 5 & $<10^{-6}$ & $-0.96$ & $<10^{-7}$ & $-1.00$ & $0.78^{\dagger}$ & $0.24$ \\
			Mistral 7B & $<10^{-7}$ & $1.00$ & $<10^{-7}$ & $1.00$ & $<10^{-3}$ & $0.89$ \\
			\glitch & $<10^{-7}$ & $1.00$ & $<10^{-7}$ & $1.00$ & $<10^{-6}$ & $0.99$ \\
			\bottomrule
		\end{tabular*}
	\end{table}
	
	\subsection{Robustness Results}
	\label{sec:robustness-results}
	
	Both \tool and \glitch use the same lexical resources, but at different points in their pipeline:
	\glitch consumes them at detection time, whereas \tool uses them only as a source of supervision and never at inference. To showcase the difference between the two approaches and to show the superiority of the \tool approach we designed a robustness test. To do so we progressively withdraw the resources and observe how each system degrades. The experiment operates on a single fixed 80/20 partition of the labelled pool into a SELECT and a HOLDOUT set, obtained with a grouped shuffle split so that lexical variants of the same key (e.g. db\_password and db-password) cannot straddle the two sides; grouping follows the project a key belongs to, falling back to its normalised leaf name where no project is recorded. The keyword pool consists of the 38 terms that \glitch makes available for the hardcoded-secret smell. For every removal budget $\kappa \in [0,38]$ we draw 30 random subsets of size $\kappa$, using a seed range disjoint from the one used for encoder, regularisation and threshold selection, so that no configuration choice is informed by the runs reported here. Within each run, a \glitch detection is suppressed only when all of the keywords it matched have been removed; for \tool, the leaves matching any removed keyword are dropped from SELECT and the classifier is retrained on what remains, at the same fixed decision threshold used throughout.
	
	We report the values of precision, recall and F1 on the positive class as mean~$\pm$~standard deviation over the 30 subsets, so that the reported variability reflects the choice of keyword subset alone, rather than a reshuffling of the data.
	
	\begin{table}[htbp]
		\centering
		\caption{Keyword-erosion results: means over 30 keyword subsets per removal budget $k$. \emph{pos.}: positives left in \textsc{select} for refitting \tool.}
		\label{tab:ablation}
		\begin{tabular*}{\textwidth}{@{\extracolsep\fill}rr rrr rrr@{}}
			\toprule
			& & \multicolumn{3}{c}{\glitch} & \multicolumn{3}{c}{\tool} \\
			\cmidrule(lr){3-5} \cmidrule(lr){6-8}
			$k$ & pos. & P & R & F1 & P & R & F1 \\
			\midrule
			0  & 519 & 0.630 & 0.698 & 0.662 & 0.816 & 0.799 & 0.807 \\
			4  & 420 & 0.627 & 0.652 & 0.638 & 0.797 & 0.760 & 0.778 \\
			8  & 356 & 0.623 & 0.609 & 0.613 & 0.790 & 0.723 & 0.752 \\
			12 & 308 & 0.625 & 0.556 & 0.581 & 0.787 & 0.681 & 0.724 \\
			16 & 248 & 0.622 & 0.481 & 0.532 & 0.783 & 0.641 & 0.697 \\
			19 & 217 & 0.621 & 0.434 & 0.495 & 0.792 & 0.618 & 0.684 \\
			22 & 181 & 0.625 & 0.377 & 0.452 & 0.796 & 0.569 & 0.651 \\
			26 & 153 & 0.626 & 0.295 & 0.379 & 0.817 & 0.507 & 0.611 \\
			30 & 104 & 0.596 & 0.221 & 0.297 & 0.840 & 0.411 & 0.527 \\
			34 &  72 & 0.512 & 0.106 & 0.154 & 0.866 & 0.307 & 0.434 \\
			38 &  46 & ---   & 0.000 & 0.000 & 0.857 & 0.173 & 0.287 \\
			\bottomrule
		\end{tabular*}
	\end{table}
	
	\begin{figure}[!tb]
		\centering
		\includegraphics[width=0.65\textwidth,trim=0 525 0 0,clip]{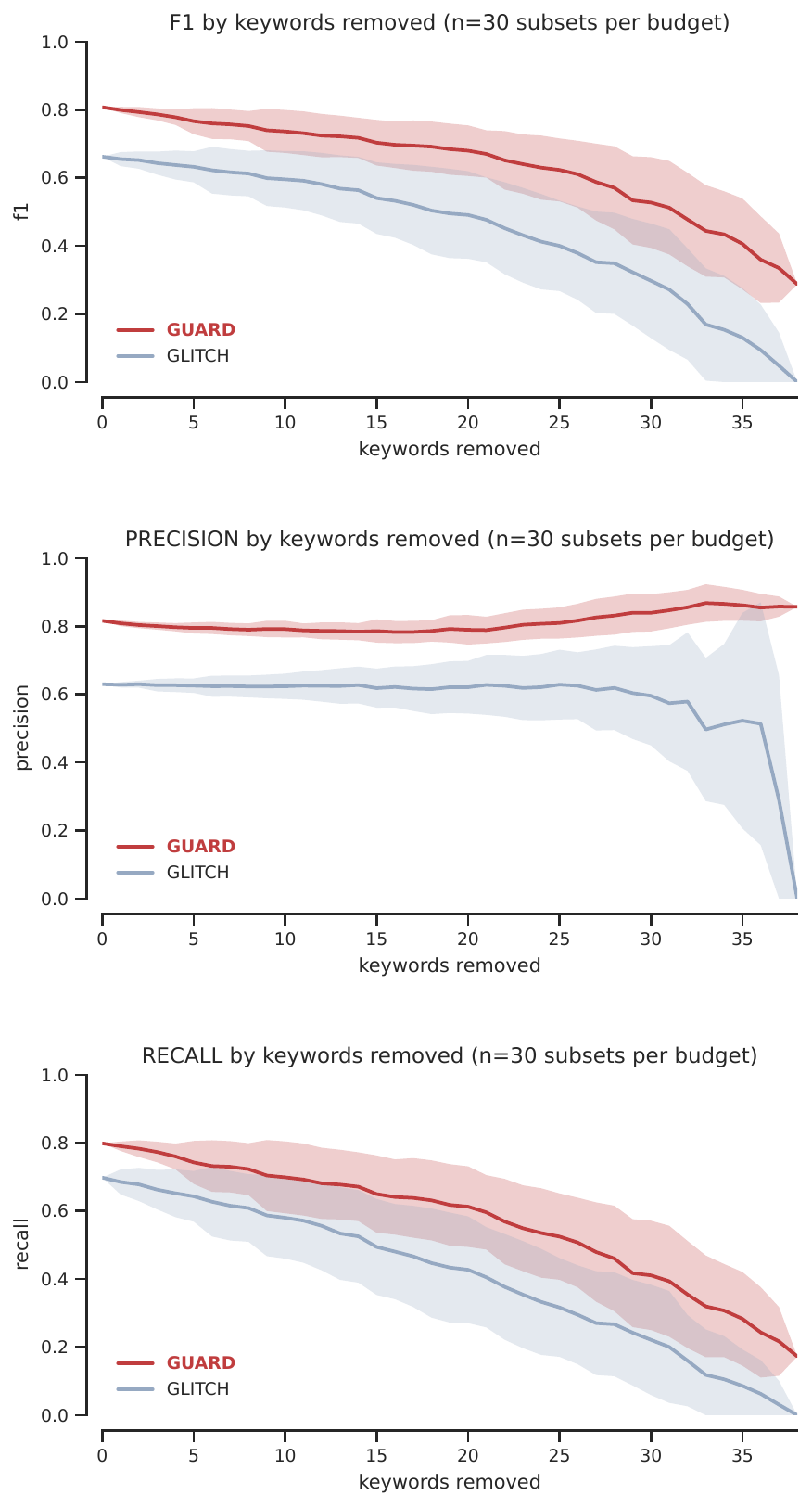}
		\caption{F1 of \tool and \glitch as keywords are removed (mean $\pm$1 SD).}
		\label{fig:kw-ablation-f1}
	\end{figure}
	\begin{figure}[!tb]
		\centering
		\includegraphics[width=0.65\textwidth,trim=0 257 0 255,clip]{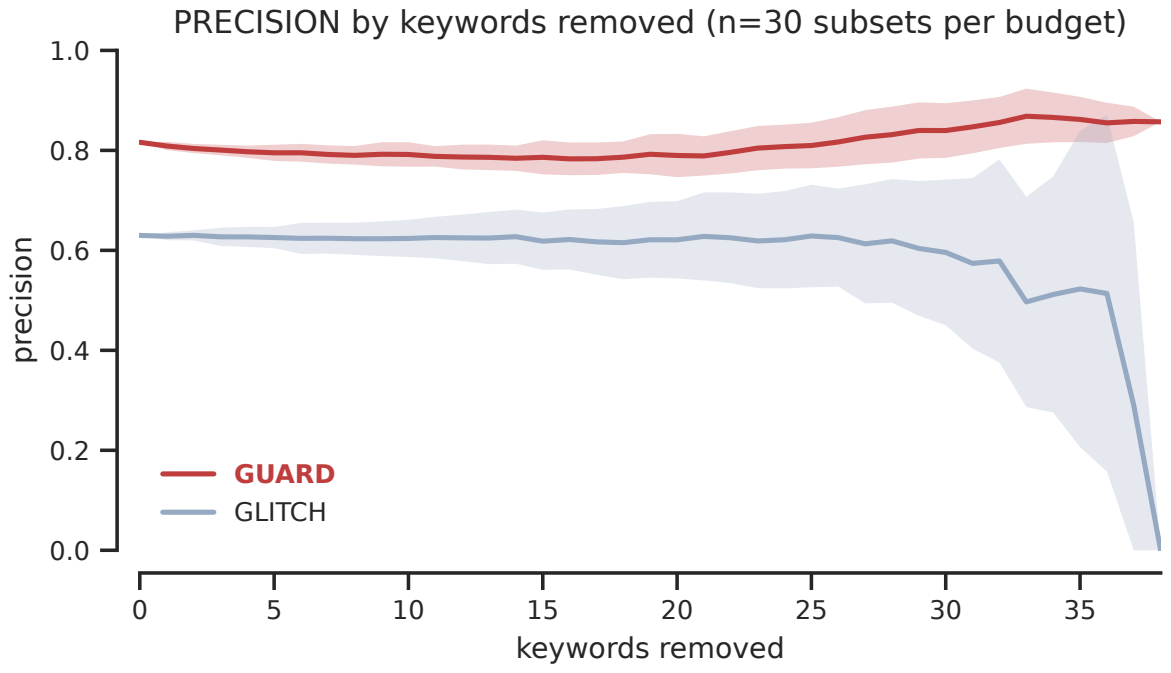}
		\caption{Precision of \tool and \glitch as keywords are removed (mean $\pm$1 SD).}
		\label{fig:kw-ablation-precision}
	\end{figure}
	\begin{figure}[!tb]
		\centering
		\includegraphics[width=0.65\textwidth,trim=0 0 0 523,clip]{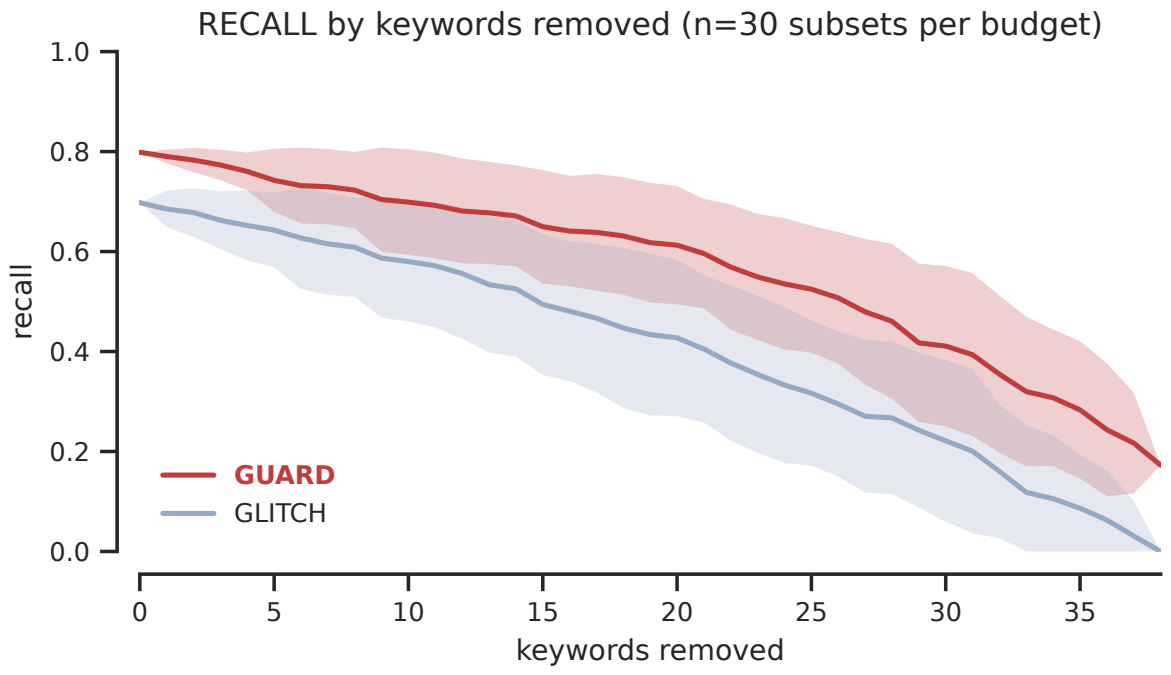}
		\caption{Recall of \tool and \glitch as keywords are removed (mean $\pm$1 SD).}
		\label{fig:kw-ablation-recall}
	\end{figure}
	
	Table~\ref{tab:ablation} and Figures~\ref{fig:kw-ablation-f1}--\ref{fig:kw-ablation-recall} summarise the outcome. With the full list, \tool attains an F1 of 0.807 against \glitch's 0.662. As keywords are withdrawn, \glitch degrades to an F1 of 0 by construction, while \tool retains an F1 of 0.287 when trained on the 46 surviving positives (8.9\% of the original 519). The gap is essentially flat over the first third of the ablation and widens thereafter, from 0.145 to 0.287 F1 points, and \tool trained after the removal of 21 of the 38 keywords still matches \glitch operating on the complete list. Notably, \tool's precision is preserved throughout the ablation, remaining within $[0.783,0.868]$ at every removal budget; the entire loss is on recall, indicating that the classifier continues to generalise from whichever supervision survives instead of memorising the lexical cues that produced it. \glitch's precision is likewise stable while it still emits detections, which is expected: removing a keyword discards its true and false positives alike, so the ratio between them is left untouched and only coverage shrinks. The two systems also differ in stability. Across keyword subsets \tool's F1 has a standard deviation of 0.075 once half the pool is removed, against 0.131 for \glitch, and \glitch's spread stays between roughly $1.2\times$ and $1.8\times$ \tool's for as long as both systems still recover a substantial share of the positives. Removing keywords therefore has a less predictable effect on \glitch, whose outcome depends on the survival of  high-coverage terms happen in the curated list.
	
	\section{Discussion}
	\label{sec:discussion}
	In this section, we discuss the results presented in Sections~\ref{sec:comparison-results} and ~\ref{sec:robustness-results}, developing additional insights on the effectiveness of \tool as a hardcoded secrets detector. We further point out some limitations of our approach, outlining for each of them some possible future directions of research.
	
	\subsection{Comparison against other Baselines}
	The statistical analysis conducted in Section~\ref{sec:comparison-results} shows that Fable~5 and Sonnet~4.6 significantly outperform \tool on both F1 and precision. However, \tool is statistically indistinguishable from both LLMs with respect to recall (Table~\ref{tab:guard_comparison_summary}). This distinction matters for the target use case: when detecting hardcoded secrets in Ansible files, a false negative (e.g., a missed hardcoded password) is more dangerous than a false positive (i.e. a flagged keyword that turns out to be benign, which a developer can quickly dismiss during review). \tool's recall parity with two frontier LLMs indicates that
	it misses approximately as few true positives as they do; the gap observed on F1 stems from a higher rate of false positives rather than an inferior ability to identify hardcoded secrets.
	
	To investigate more in depth how \tool compares against the Claude LLM baselines, we measured the actual API cost of the latter on the 5{,}643 keywords in our evaluation set. Table~\ref{tab:cost} summarizes the costs at a glance.
	\begin{table}[htbp]
		\centering
		\caption{Inference cost of classifying the $5{,}643$ keywords of the evaluation set.}
		\label{tab:cost}
		\begin{tabular*}{\textwidth}{@{\extracolsep\fill}lrrr@{}}
			\toprule
			Method & Tokens & Cost (USD) & Cost / 1K keywords \\
			\midrule
			Fable 5 & $\sim$30,000 & \$0.57 & \$0.101 \\
			Sonnet 4.6 & $\sim$60,000 & \$0.25 & \$0.044 \\
			\tool & --- & $\sim$\$0 & $\sim$\$0 \\
			\bottomrule
		\end{tabular*}
	\end{table}
	In particular, classifying the full set cost \$0.57 with Fable~5 (using approximately 30{,}000 tokens) and \$0.25 with Sonnet~4.6 (using approximately 60{,}000 tokens), for a combined \$0.82. Notably, Fable~5 consumed half as many tokens as Sonnet~4.6, yet it cost more than twice. By contrast, \tool's inference cost is a single forward pass through a logistic regression model -- on the order of microseconds on a single CPU core, with no metered pricing and no dependency on an external API. Scaled to a realistic deployment of continuous scanning of IaC repositories on every commit, across potentially thousands of files and pipelines, the API cost of an LLM-based approach grows linearly with usage and can constitute a significant expense. On the other hand, \tool's marginal cost remains effectively zero. This difference is particularly relevant for hardcoded secrets detection, which is naturally suited to high-frequency invocation (e.g., as a CI/CD pipeline gate) rather than one-shot analysis.
	
	Additionally, Ansible IaC files frequently contain internal infrastructure details, such as hostnames, network topology, and service configuration, beside the credentials that misconfiguration detectors aim to identify. Sending such files, or excerpts thereof, to a third-party API for classification (such as the one provided by a commercial LLM) raises an obvious confidentiality concern for organizations with strict data governance requirements. On the other hand, \tool avoids this concern entirely, since it can be trained and deployed entirely on-premises.
	
	From an interpretability perspective, the decision boundary of the logistic regression model embedded in \tool is directly inspectable: each feature's learned coefficient indicates its contribution towards the classification decision, allowing a security analyst to understand and audit \emph{why} a given keyword was flagged. This is a desirable property for a security tool, where false positives and false negatives both need to be explainable to the team responsible for triaging alerts. On the contrary, LLM-based classification does not offer this level of transparency, especially when considering closed models like Fable 5 and Sonnet 4.6 used in our experiments. As a matter of fact, even if an LLM can produce a justification for its output in natural language, that justification is not necessarily an accurate account of the computation that produced the decision.
	
	To summarize, the comparison results indicate that the choice between \tool and an LLM-based classifier should not be just a matter of accuracy metrics, but rather a tradeoff against different properties that are relevant in a real-world deployment. In particular, \tool achieves recall competitive with frontier LLMs at negligible inference cost, with deterministic and fully interpretable predictions, and without any dependency on third-party infrastructure or the transmission of potentially sensitive configuration data. Its lower precision relative to the two LLMs is the main cost of this tradeoff, and represents a natural direction for future work, for instance by incorporating a lightweight post-hoc filtering stage to reduce spurious detections without sacrificing recall.
	
	\subsection{Robustness against Keyword Erosion}
	\label{sec:discussion-robustness}
	The ablation of Section~\ref{sec:robustness-results} is not a single experiment applied to two systems, and reading it as one would overstate what it shows. \glitch and \tool draw on the same keyword list, but they depend on it for different things: \glitch consumes it at detection time, so withdrawing a term removes the mechanism by which a key is recognised, whereas \tool consumes it only through the labels it was trained on, so withdrawing a term removes training examples and leaves inference untouched. The curves therefore measure two different quantities, and the interesting comparison is not that one degrades faster than the other, which follows from the design, but what each system loses when the resource is withdrawn.
	
	For \glitch, what is lost is the detector itself. Its precision remains flat for as long as it emits detections, which we should be careful not to read as resilience: removing a keyword discards the true and the false positives it matched in the same proportion, so the ratio between them is arithmetically unchanged while coverage shrinks. What degrades is recall, monotonically and without a floor, until the vocabulary is exhausted and detection ceases altogether. For \tool, what is lost is supervision. Its precision is likewise preserved, but for a different reason: the classifier fitted on the surviving key names continues to place its decision boundary correctly, and the keys it still flags are still overwhelmingly secrets. Recall falls because fewer and fewer regions of the namespace are represented among the examples it has seen. The distinction matters in deployment. A rule-based detector whose list has fallen behind current naming practice becomes silent, and silence is indistinguishable from a clean repository; a learned detector trained on an outdated sample becomes narrower, but what it reports remains trustworthy.
	
	The most informative point of the curve is its right end. At full removal, \tool is trained on the 46 positive leaves that none of \glitch's 38 keywords matches, that is, precisely on the key names its regex-based counterpart is constitutionally unable to see, and from these it recovers $17.3\%$ of the positives in the \textsc{holdout} at a precision of $0.857$. Those detections are, by construction, not attributable to any lexical cue in the ruleset. This is the claim the experiment was designed to support: the advantage reported in Section~\ref{sec:comparison-results} is not a better-fitted vocabulary, because it survives the vocabulary's removal.
	
	The variability across keyword subsets carries a separate, more practical message. At any given removal budget \glitch's outcome is between roughly 1.2 and 1.8 times as dispersed as \tool's, meaning that its effectiveness depends not only on how many terms the list contains but on which ones: a handful of high-coverage names account for most of its recall, and a curator who omits them loses far more than the count of missing entries suggests. Since the space of admissible key names is unbounded and no coverage measure over it exists, this dependency cannot be audited from the ruleset alone. \tool's shallower spread reflects that no individual name is load-bearing for it.
	
	Three properties of the design bound these conclusions. First, a \glitch detection is suppressed only when \emph{every} keyword it matched has been removed, which is the most favourable assumption we could make on its behalf; its curve is therefore an upper bound on what a genuinely shorter list would have caught. Second, the degradation we attribute to lexical erosion is confounded with training-set size: \tool is retrained on progressively fewer positives, and part of the recall it loses would have been lost to any comparable reduction. Separating the two requires a control in which \textsc{select} is subsampled at random to the same number of positives, which we leave to future work; we note only that the confound cannot explain the preserved precision, which is the property the argument rests on. Third, in the last few removal budgets an increasing share of subsets leaves \glitch with no detections at all, for which precision is undefined and conventionally scored as zero; the apparent collapse of its precision in the rightmost part of Figure~\ref{fig:kw-ablation-precision} is an artefact of that convention rather than a
	measured degradation.
	
	\subsection{Limitations and Future Works}
	\label{sec:limitations}
	
	We conclude the discussion section by elaborating on a few limitations related to our findings, complementing the more specific caveats already noted in Sections~\ref{sec:comparison-results} and~\ref{sec:discussion-robustness}, and for each we outline a direction for future work that would address it.
	
	The classifier used by \tool was selected among several alternatives (kNN, RF, and two graph-based semi-supervised methods) through the systematic sweep described in Section~\ref{sec:tuning}, while these alternatives were themselves configured only through a brief, manual exploration of hyperparameter values rather than an equivalent systematic procedure; as we do not present formal statistical claims about this internal comparison in the main text (Section~\ref{sec:tuning}), this asymmetry does not bear on the central claims of the paper, which concern \tool's comparison against \glitch and the LLM baselines. A natural extension is to subject every candidate classifier to the same systematic sweep used for logistic regression, turning the current internal comparison into a fully controlled ablation.
	
	Our labels are projected onto leaf keys from parameter-level \texttt{no\_log} designations collected by Opdebeeck \textit{et al.}~\cite{opdebeeck2025smelling}, a process that discards the module-level context in which each designation was made. Conflicts between occurrences of the same leaf are resolved in favour of sensitivity, and a substantial share of the negative class is obtained by promoting undesignated, recurring leaves rather than by an explicit \texttt{no\_log = False} designation. We estimated the error rate of this promotion heuristic at $0.50\%$ through manual review of a random sample, but a residual amount of label noise inherited from this construction cannot be ruled out, and could affect all methods compared in Section~\ref{sec:comparison-results} to a similar degree. Future work could extend the manually verified sample beyond the $200$ leaves reviewed here, or construct a fully manually annotated benchmark that avoids the promotion heuristic altogether, to directly quantify its impact on the reported metrics.
	
	Our evaluation is confined to Ansible playbooks and to a single source of ground truth for hardcoded secrets. We have not evaluated \tool on other IaC languages such as Chef, Puppet, or Terraform, nor against alternative definitions or annotations of hardcoded-secret smells. The semantic classifier itself is not specific to Ansible beyond the contextualization phase described in Section~\ref{sec:pipeline}, but its generalization to other ecosystems and to differently constructed ground truths remains untested; we outline this direction, together with the extension to other security smells such as \emph{Suspicious Comments}, in Section~\ref{sec:conclusion}.
	
	The API costs reported in Section~\ref{sec:comparison-results} correspond to a single classification pass of each LLM baseline over the full evaluation set, rather than to an average over repeated runs as for the accuracy metrics. Token consumption, and consequently cost, for a given LLM can vary across repeated calls to the same input, so these figures should be read as representative point estimates instead of precise per-run costs; the orders-of-magnitude gap with \tool's inference cost is nonetheless unlikely to be affected by this variability.
	
	As stated in Section~\ref{sec:threat-model}, \tool defends against an adversary with read access to a project's committed source, and treats a credential's validity as out of scope. A credential that is invalidated before an adversary can exploit it, or that is recoverable only through a channel other than the committed text, falls outside what \tool is designed to detect, and our evaluation does not characterize the practical impact of these exclusions on real-world deployments. Future work could integrate \tool with secret-rotation and credential-validity signals, where available, or assess through a field study with security teams how these exclusions affect the practical utility of the tool in a real development workflow.
	
	Further, our threat model assumes that key names are chosen for legibility, rather than to evade detection; an adversary who also controls the playbook and deliberately selects non-suggestive key names to conceal a credential falls outside this assumption. Since \tool's classifier is learned rather than regex-based, characterizing its robustness to such adversarial attacks is an open question that we leave to future work.

	\section{Related Work}
	\label{sec:related}
	In this section, we review the literature on security in IaC environments and on the detection of their security weaknesses, laying the groundwork for the contributions of \tool.
	
	Rahman \textit{et al.}~\cite{Rahman2019} were the first to frame the problem of \emph{security smells}, coding patterns in IaC configuration files that indicate potential security weaknesses, and proposed SLIC, a static analysis tool that identifies such misconfigurations through hand-written regular expressions. Improving on this idea, Rahman \textit{et al.}~\cite{rahman2021slac} developed SLAC, a more refined rule-based tool targeting Ansible and Chef scripts. Building on these studies, Saavedra \textit{et al.}~\cite{saavedra2023polyglot} introduced \glitch, a framework that detects security smells across several IaC technologies, including Ansible, Chef, and Puppet. \glitch transforms IaC scripts into an intermediate representation, which allows a single set of smell detectors to be applied uniformly across technologies and several smells to be identified in one pass. Konala \textit{et al.}~\cite{konala2023sok} survey and categorise the resulting landscape of IaC security tools, and note the persistent need for techniques that keep pace with emerging security challenges. Collectively, these works establish security smells as a first-class concern for the reliability of deployed infrastructure, while sharing a common reliance on manually curated regular expressions.
	
	More recently, machine learning models have been applied to the same problem, shifting detection from regular expressions towards data-driven decisions. Closest to our work, Opdebeeck \textit{et al.}~\cite{opdebeeck2025smelling} predict whether an Ansible \emph{module parameter} expects secret data, using the \texttt{no\_log} designations that module authors attach to their argument specifications as ground truth. They report that Random Forest reaches a precision of 93.5\% at a recall of 72.7\%, that zero-shot language models attain a recall of up to 90.4\%, and that fine-tuning raises precision to 99.8\%. Their results demonstrate that parameter names and their surrounding documentation carry a learnable signal, and it is their oracle that we project onto leaf keys to obtain the labels used in this work (Section~\ref{sec:dataset}).
	
	Nonetheless, we do not compare \tool against~\cite{opdebeeck2025smelling} directly, for three reasons that concern what is being classified. First, the inputs differ: their models consume a parameter together with its natural-language documentation and its declared type, all of which are available in a module's argument specification. \tool operates one level down, on the key of an unresolved assignment inside a playbook, where neither documentation nor type declaration exists and the identifier is the only signal; their classifiers cannot be evaluated on our input without being supplied features that are absent at the point where detection must happen. Second, their designations are our supervision. Scoring their models against a ground truth we derive from the same \texttt{no\_log} annotations would measure agreement with the source of the labels rather than detection performance on infrastructure code. Third, the two tools answer different questions at different moments: Opdebeeck et al.~\cite{opdebeeck2025smelling} characterises a module's interface, a property fixed once by the module author, whereas \tool inspects the code a developer is about to commit, where the same parameter may or may not carry a hardcoded value. We therefore treat their work as the origin of our ground truth and as complementary evidence for the semantic hypothesis, and reserve empirical comparison for the tools that operate on the same artefact as \tool, namely \glitch and the LLM baselines of Section~\ref{sec:comparison-results}.
	
	A recent preprint by Mei and Fu~\cite{mei26} proposes \emph{IntelliSA}, which pairs \glitch's symbolic rules with a distilled neural false-positive filter trained on pseudo-labels from an LLM teacher, evaluated across nine security smells and three IaC technologies. Because the neural component only re-scores \glitch's own candidate warnings, it can improve precision but, as the authors state, it cannot recover smells that \glitch's rules fail to surface in the first place; on the hard-coded-secret smell specifically, this trade-off is visible in their own results, where precision rises to $0.79$ but recall falls to $0.51$. \tool addresses the same limitation from the opposite direction: instead of filtering a rule-based candidate set, it replaces the candidate-generation step for hardcoded secrets entirely with a classifier over key names, and Section~\ref{sec:robustness-results} shows this design continues to recognise secrets whose keywords are absent from \glitch's regular expressions. The two methods are evaluated on different oracles and task granularities, so their reported metrics are not directly comparable, but both~\cite{mei26} and our work independently confirm regex-based detection's core weakness.
	
	Beside the detection of misconfiguration in IaC configuration files, a parallel line of work detects committed secrets in git repositories by inspecting the values instead of the keys that carry them. Meli \textit{et al.}~\cite{meli2019git} conducted the first large-scale longitudinal study of secret leakage on GitHub, targeting private key files and eleven platforms whose API keys have distinctive formats, and a family of scanners built on the same principle is now in routine use, including gitleaks,\footnote{\url{https://github.com/gitleaks/gitleaks}} truffleHog,\footnote{\url{https://github.com/trufflesecurity/trufflehog}} and git-secrets,\footnote{\url{https://github.com/awslabs/git-secrets}} which combine regular expressions and entropy analysis to flag strings that resemble credentials, API keys, or private key material anywhere in a repository's history. Their reach, however, is bounded by what a value reveals about itself: a scanner recognises a string that looks like a credential, through a known format or through high entropy. The secret in Listing~1 is \texttt{ChangeThisPassword}, which has neither. Weak, human-chosen, or placeholder credentials, precisely those a hardcoded-secret smell is meant to surface, are indistinguishable from ordinary configuration values when examined in isolation, and only the key that carries them marks them as sensitive. The two approaches are therefore complementary rather than competing: value-based scanning finds strong secrets in arbitrary positions, whereas \tool finds arbitrary secrets in positions that developers use for secrets.
	
	\section{Conclusion}
	\label{sec:conclusion}
	Hardcoded secrets are the one security smell in Infrastructure as Code whose detection cannot be entirely reduced to a regular expression pattern. The weakness resides in the name of a configuration key, and that name is chosen freely by whoever writes the playbook, so the set of identifiers a detector must recognise is unbounded and rows with the practices of the developers it is meant to protect. Regex-based tools address this issue with curated keyword lists, which record what has already been observed and impose a maintenance burden with no natural stopping point.
	
	We presented \tool, a detector that replaces the keyword list with a learned model of what a secret-bearing key name looks like. \tool encodes each candidate key with a frozen sentence transformer and classifies it with an $\ell_2$-regularised logistic regression, after resolving cross-file variable references and dispatching the syntactically decidable smells to regular expressions. Across 30 paired runs, \tool outperforms the state-of-the-art rule-based detector \glitch, and its recall is statistically indistinguishable from that of two frontier zero-shot LLMs; the gap that remains is one of precision, that is, of spurious alerts a reviewer dismisses rather than credentials the tool fails to find. Withdrawing the keyword list through an ablation experiment confirms that this advantage is not a better-fitted vocabulary: as the 38 terms \glitch uses for this smell are removed, regex-based detection degrades predictably to an F1 of $0$, whereas \tool, retrained on whichever key names survive, still matches \glitch's unablated performance after 21 of them are gone ,and retains an F1 of $0.287$ from $46$ positive examples, at a precision that never leaves $[0.783, 0.868]$. What \tool loses when supervision is withdrawn is coverage, not reliability.
	
	These results should be read against the two properties of the evaluation that bound them. Our labels are projected onto leaf keys from parameter-level \texttt{no\_log} designations, so a key that is sensitive in one module and benign in another receives a single label, and \tool must commit to a decision that the context would otherwise resolve; and the detector is deliberately denied that context, seeing an identifier rather than the task in which it occurs. Both choices make the task harder than the one solved upstream, and both leave room that a richer input could recover.
	
	Two directions follow naturally. The first is precision: a lightweight post-hoc filtering stage, applied only to keys \tool already flags, would address the one metric on which frontier LLMs remain ahead without spending their inference cost on the entire corpus or forfeiting the deterministic, on-premises deployment that motivates \tool in the first place. The second is scope. \emph{Suspicious Comments} exhibits the same gap between the pattern and the concept that motivated this work, a comment warning about test credentials carries the signal without containing \texttt{TODO}, and the approach transfers to it directly. More broadly, nothing in \tool is specific to Ansible beyond the contextualization phase: the semantic classifier operates on identifiers, which every IaC language has.
	
	\subsection*{Acknowledgments}
	The authors wish to thank Eva Tuba for helpful discussion and comments on the experimental design for the comparison of \tool with the other detection baselines.

	\bibliographystyle{abbrv}
	\bibliography{guard-bib}
	
\end{document}